\let\ManuscriptKernelLabel\label
\documentclass[aps,prl,reprint,superscriptaddress,amsmath,amssymb,nofootinbib]{revtex4-2}
\usepackage[T1]{fontenc}
\usepackage{textcomp,graphicx,booktabs,color}
\usepackage{microtype}
\makeatletter
\IfFormatAtLeastTF{2023-06-01}{%
  \let\label\ManuscriptKernelLabel
  \let\ltx@label\label %
}{}
\makeatother
\usepackage[hidelinks]{hyperref}
\AddToHook{env/thebibliography/begin}{\rightskip=0pt plus 2em\relax\parfillskip=0pt plus 1fil\relax}
\makeatletter
\newcommand{\figtype}{\def\@captype{figure}}
\newcommand{\tabtype}{\def\@captype{table}}
\makeatother
\hypersetup{pdftitle={Three-dimensional coherent transport of neutral-atom qubit arrays},pdfsubject={Axial transport and array-wide static echo reference}}
\begin{document}
\ifcsname T1+lmr\endcsname
\DeclareFontShape{T1}{lmr}{m}{it}{<-9>ec-lmri9 <9-10>ec-lmri9 <10->ec-lmri10}{}
\DeclareFontShape{T1}{lmr}{bx}{n}{<-8>ec-lmbx6 <8-11>ec-lmbx9 <11->ec-lmbx12}{}
\fi

\title{Three-dimensional coherent transport of neutral-atom qubit arrays}
\author{\mbox{Yu-Cheng Duan}}
\thanks{These authors contributed equally to this work.}
\affiliation{Hefei National Research Center for Physical Sciences at the Microscale and Department of Modern Physics, University of Science and Technology of China, Hefei 230026, China}
\affiliation{Shanghai Research Center for Quantum Science and CAS Center for Excellence in Quantum Information and Quantum Physics, University of Science and Technology of China, Shanghai 201315, China}
\affiliation{Hefei National Laboratory, University of Science and Technology of China, Hefei 230088, China}
\author{\mbox{Huai-Fei Liang}}
\thanks{These authors contributed equally to this work.}
\affiliation{Hefei National Research Center for Physical Sciences at the Microscale and Department of Modern Physics, University of Science and Technology of China, Hefei 230026, China}
\affiliation{Shanghai Research Center for Quantum Science and CAS Center for Excellence in Quantum Information and Quantum Physics, University of Science and Technology of China, Shanghai 201315, China}
\affiliation{Hefei National Laboratory, University of Science and Technology of China, Hefei 230088, China}
\author{\mbox{Zi-Feng Li}}
\thanks{These authors contributed equally to this work.}
\affiliation{Hefei National Research Center for Physical Sciences at the Microscale and Department of Modern Physics, University of Science and Technology of China, Hefei 230026, China}
\affiliation{Shanghai Research Center for Quantum Science and CAS Center for Excellence in Quantum Information and Quantum Physics, University of Science and Technology of China, Shanghai 201315, China}
\affiliation{Hefei National Laboratory, University of Science and Technology of China, Hefei 230088, China}
\author{\mbox{Hao-Nan Lin}}
\affiliation{Hefei National Research Center for Physical Sciences at the Microscale and Department of Modern Physics, University of Science and Technology of China, Hefei 230026, China}
\affiliation{Shanghai Research Center for Quantum Science and CAS Center for Excellence in Quantum Information and Quantum Physics, University of Science and Technology of China, Shanghai 201315, China}
\affiliation{Hefei National Laboratory, University of Science and Technology of China, Hefei 230088, China}
\author{\mbox{Le-Tian Zheng}}
\affiliation{Hefei National Research Center for Physical Sciences at the Microscale and Department of Modern Physics, University of Science and Technology of China, Hefei 230026, China}
\affiliation{Shanghai Research Center for Quantum Science and CAS Center for Excellence in Quantum Information and Quantum Physics, University of Science and Technology of China, Shanghai 201315, China}
\affiliation{Hefei National Laboratory, University of Science and Technology of China, Hefei 230088, China}
\author{\mbox{You Li}}
\affiliation{Hefei National Research Center for Physical Sciences at the Microscale and Department of Modern Physics, University of Science and Technology of China, Hefei 230026, China}
\affiliation{Shanghai Research Center for Quantum Science and CAS Center for Excellence in Quantum Information and Quantum Physics, University of Science and Technology of China, Shanghai 201315, China}
\affiliation{Hefei National Laboratory, University of Science and Technology of China, Hefei 230088, China}
\author{\mbox{Tai-Ran Hu}}
\affiliation{Hefei National Research Center for Physical Sciences at the Microscale and Department of Modern Physics, University of Science and Technology of China, Hefei 230026, China}
\affiliation{Shanghai Research Center for Quantum Science and CAS Center for Excellence in Quantum Information and Quantum Physics, University of Science and Technology of China, Shanghai 201315, China}
\affiliation{Hefei National Laboratory, University of Science and Technology of China, Hefei 230088, China}
\author{\mbox{Zhou-Chen Deng}}
\affiliation{Hefei National Research Center for Physical Sciences at the Microscale and Department of Modern Physics, University of Science and Technology of China, Hefei 230026, China}
\affiliation{Shanghai Research Center for Quantum Science and CAS Center for Excellence in Quantum Information and Quantum Physics, University of Science and Technology of China, Shanghai 201315, China}
\affiliation{Hefei National Laboratory, University of Science and Technology of China, Hefei 230088, China}
\author{\mbox{Xu-Zhao-Qiu Zeng}}
\affiliation{Hefei National Research Center for Physical Sciences at the Microscale and Department of Modern Physics, University of Science and Technology of China, Hefei 230026, China}
\affiliation{Shanghai Research Center for Quantum Science and CAS Center for Excellence in Quantum Information and Quantum Physics, University of Science and Technology of China, Shanghai 201315, China}
\affiliation{Hefei National Laboratory, University of Science and Technology of China, Hefei 230088, China}
\author{\mbox{Yi-Chen Zhu}}
\affiliation{New Cornerstone Science Laboratory, Department of Physics, The University of Hong Kong, Hong Kong}
\author{\mbox{Qi Zhang}}
\affiliation{Hefei National Research Center for Physical Sciences at the Microscale and Department of Modern Physics, University of Science and Technology of China, Hefei 230026, China}
\affiliation{Shanghai Research Center for Quantum Science and CAS Center for Excellence in Quantum Information and Quantum Physics, University of Science and Technology of China, Shanghai 201315, China}
\affiliation{Hefei National Laboratory, University of Science and Technology of China, Hefei 230088, China}
\author{\mbox{Xiang-Can Cheng}}
\affiliation{Hefei National Research Center for Physical Sciences at the Microscale and Department of Modern Physics, University of Science and Technology of China, Hefei 230026, China}
\affiliation{Shanghai Research Center for Quantum Science and CAS Center for Excellence in Quantum Information and Quantum Physics, University of Science and Technology of China, Shanghai 201315, China}
\affiliation{Hefei National Laboratory, University of Science and Technology of China, Hefei 230088, China}

\author{\mbox{He Chen}}
\affiliation{Hefei National Research Center for Physical Sciences at the Microscale and Department of Modern Physics, University of Science and Technology of China, Hefei 230026, China}
\affiliation{Shanghai Research Center for Quantum Science and CAS Center for Excellence in Quantum Information and Quantum Physics, University of Science and Technology of China, Shanghai 201315, China}
\affiliation{Hefei National Laboratory, University of Science and Technology of China, Hefei 230088, China}
\author{\mbox{Tian-Cheng Zhang}}
\affiliation{Department of Mechanical Engineering, The University of Hong Kong, Hong Kong}
\author{\mbox{Qian Tan}}
\affiliation{Department of Electronic Engineering and Information Science, University of Science and Technology of China, Hefei 230026, China}
\author{\mbox{Jun Rui}}
\affiliation{Hefei National Research Center for Physical Sciences at the Microscale and Department of Modern Physics, University of Science and Technology of China, Hefei 230026, China}
\affiliation{Shanghai Research Center for Quantum Science and CAS Center for Excellence in Quantum Information and Quantum Physics, University of Science and Technology of China, Shanghai 201315, China}
\affiliation{Hefei National Laboratory, University of Science and Technology of China, Hefei 230088, China}
\author{\mbox{Ming-Cheng Chen}}
\affiliation{Hefei National Research Center for Physical Sciences at the Microscale and Department of Modern Physics, University of Science and Technology of China, Hefei 230026, China}
\affiliation{Shanghai Research Center for Quantum Science and CAS Center for Excellence in Quantum Information and Quantum Physics, University of Science and Technology of China, Shanghai 201315, China}
\affiliation{Hefei National Laboratory, University of Science and Technology of China, Hefei 230088, China}
\author{\mbox{Rui Lin}}
\email{lr87@mail.ustc.edu.cn}
\affiliation{Hefei National Research Center for Physical Sciences at the Microscale and Department of Modern Physics, University of Science and Technology of China, Hefei 230026, China}
\affiliation{Shanghai Research Center for Quantum Science and CAS Center for Excellence in Quantum Information and Quantum Physics, University of Science and Technology of China, Shanghai 201315, China}
\affiliation{Hefei National Laboratory, University of Science and Technology of China, Hefei 230088, China}
\author{\mbox{Yu-Hao Deng}}
\email{dengyh@ustc.edu.cn}
\affiliation{Hefei National Research Center for Physical Sciences at the Microscale and Department of Modern Physics, University of Science and Technology of China, Hefei 230026, China}
\affiliation{Shanghai Research Center for Quantum Science and CAS Center for Excellence in Quantum Information and Quantum Physics, University of Science and Technology of China, Shanghai 201315, China}
\affiliation{Hefei National Laboratory, University of Science and Technology of China, Hefei 230088, China}
\author{\mbox{Chao-Yang Lu}}
\email{cylu@ustc.edu.cn}
\affiliation{Hefei National Research Center for Physical Sciences at the Microscale and Department of Modern Physics, University of Science and Technology of China, Hefei 230026, China}
\affiliation{Shanghai Research Center for Quantum Science and CAS Center for Excellence in Quantum Information and Quantum Physics, University of Science and Technology of China, Shanghai 201315, China}
\affiliation{Hefei National Laboratory, University of Science and Technology of China, Hefei 230088, China}
\author{\mbox{Jian-Wei Pan}}
\email{pan@ustc.edu.cn}
\affiliation{Hefei National Research Center for Physical Sciences at the Microscale and Department of Modern Physics, University of Science and Technology of China, Hefei 230026, China}
\affiliation{Shanghai Research Center for Quantum Science and CAS Center for Excellence in Quantum Information and Quantum Physics, University of Science and Technology of China, Shanghai 201315, China}
\affiliation{Hefei National Laboratory, University of Science and Technology of China, Hefei 230088, China}
\date{\today}

\begin{abstract}
Moving qubits while preserving quantum coherence is a defining feature of reconfigurable neutral-atom processors. Yet coherent qubit transport remained confined to a single plane, where routing congestion and a finite field of view limit scaling.
Here we demonstrate coherent out-of-plane transport and parallel three-dimensional reconfiguration by independently controlling the optical phase of each holographic tweezer in space and time.
Entangled qubits transported along independent axial trajectories retain 99.4\% of bell pair fidelity after $16~\mu\mathrm{m}$ of cumulative travel. In dense, three dimensional arrays with $5~\mu\mathrm{m}$ spacing, programming relative phases between axial neighbors raises assembly survival from 72.1\% to 99.0\%. We also perform parallel interlayer block permutations with >99.8\% retention, and layer-selective state manipulation with >96\% success.
Together, these results lay the groundwork for neutral-atom array experiments beyond planar architectures.
\end{abstract}

\maketitle\raggedbottom

Neutral-atom arrays are a leading platform for quantum simulation~\cite{Semeghini_spin-liquid_2021_Lukin,Scholl_2D-antiferromagnets_2021_Browaeys,Zeiher_Rydberg-dressing_2016_Gross} and fault-tolerant quantum computation~\cite{Bluvstein_logical_2024_Lukin,Zhang_erasure-conversion_2026_Thompson,Manetsch_6100-qubits_2025_Endres,Graham_multiqubit_2022_Saffman}, distinguished by their ability to rewire qubit connectivity through coherent transport in optical tweezers~\cite{Bluvstein_coherent-transport_2022_Lukin,Beugnon_2D-transport_2007_Grangier,Kaufman_spin-exchange_2015_Regal,Wang_fiber-transfer_2026_Xu}.
So far, these reconfigurable processors are constrained in a single focal plane~\cite{Bluvstein_fault-tolerant_2026_Lukin}. As arrays scale, this planar layout hits two geometric bottlenecks: collision-free in-plane routing~\cite{Barredo_2D-assembly_2016_Browaeys,Sheng_minimal-moves_2021_Zhan,Schymik_tweezer-assembly_2020_Lahaye} forces convoluted detours, and adjacent zones rapidly exhaust the microscope objective's field of view.

\begin{figure}[!t]\centering
\includegraphics[width=\columnwidth]{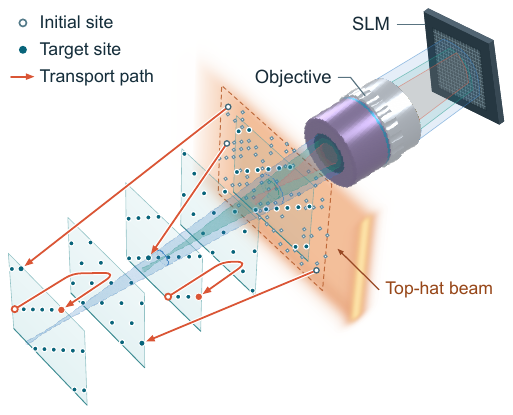}
\caption{Three-dimensional atom transport. A spatial light modulator (SLM) steers tweezers from the loading plane (dashed outline) to target layers (straight arrows) in parallel. Curved arrows show atoms leaving and reentering a layer to bypass occupied sites. Combining axial transport with a transverse top-hat beam enables selective operations in axially \mbox{separated zones}.}
\label{fig:1}\end{figure}

Extending coherent control along the optical axis resolves both bottlenecks: atoms bypass occupied sites, stacked zones share one lateral footprint, and dense three-dimensional (3D) lattices ~\cite{Barredo_3D-assembly_2018_Browaeys,Kumar_3D-sorting_2018_Weiss,Lee_3D-rearrangement_2016_Ahn,Schlosser_Talbot_2023_Birkl,Lin_AI-SLM_2025_Pan} can be assembled directly (Fig.~\ref{fig:1}).
Dynamic holography with a spatial light modulator (SLM) offers a scalable route towards such reconfiguration by steering individual tweezers along independent 3D trajectories in parallel.
Yet \textit{coherent} 3D operation requires controlling each tweezer's optical phase in both time and space: transient field overlap during SLM updates turns inter-frame phase mismatches into dephasing trap-depth fluctuations~\cite{Lin_AI-SLM_2025_Pan,Kim_dynamic-holography_2016_Ahn,Knottnerus_phase-interpolation_2025_Schreck,Huang_phase-stable_2026_Liu}, whereas intra-frame interference between closely spaced traps distorts the trapping potential.

\begin{figure*}[!t]\centering
\includegraphics[width=1.0\textwidth]{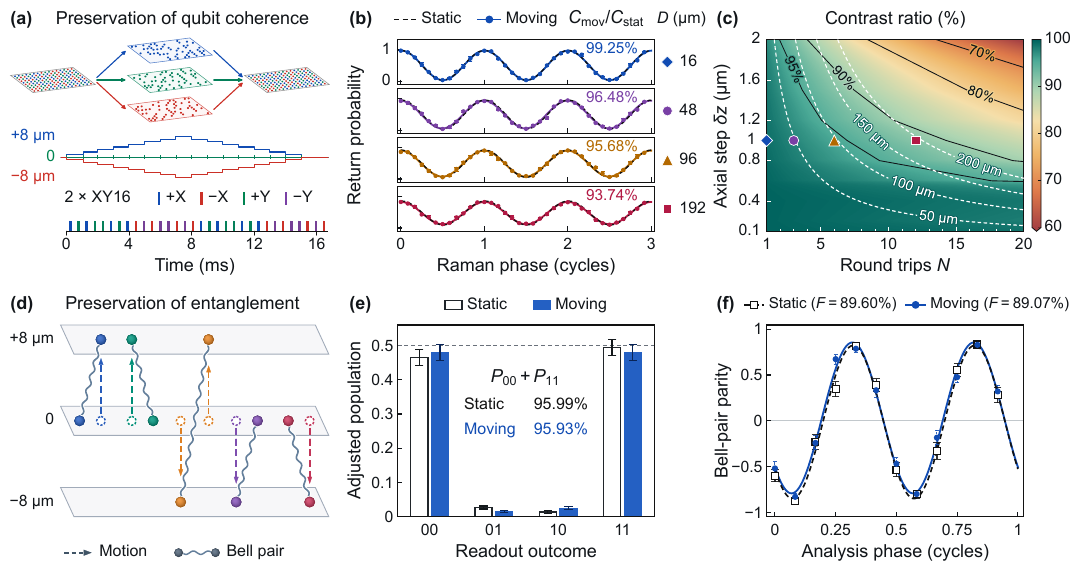}
\caption{Single-qubit coherence and Bell-state fidelity after axial transport of $^{87}\mathrm{Rb}$.
\textbf{(a)}~Of 160 sites, 54 move up first (blue), 53 down first (red), and 53 remain at $z=0$ (green). Ticks on the green trace mark frame starts. Colored bars on the time axis indicate Raman pulse axes.
\textbf{(b)}~Return probability versus final Raman phase. Points pool counts from both moving groups at each phase. Percentages give the ratio of moving (solid) to static (dashed) fringe contrasts from sinusoidal fits at equal echo times.
\textbf{(c)}~Contrast ratios evaluated from four-phase exponential decay fits. Solid contours mark constant contrast ratios, dashed curves mark fixed distances $D=16N|\delta z|$, and symbols locate the scans in (b).
\textbf{(d)}~Five Bell pairs (wavy lines) at the turning point of one round trip. The two atoms in the central pair move in opposite directions. Only one moves in each remaining pair. Dashed arrows trace $8~\mu\mathrm{m}$ excursions from initial sites (open circles). Initial spacings are $\approx4~\mu\mathrm{m}$ within pairs and $38~\mu\mathrm{m}$ between adjacent pair centers (not to scale).
\textbf{(e)}~Computational-basis populations and \textbf{(f)}~parity oscillations for a fixed hologram (Static) and one round trip (Moving). Curves in (f) are sinusoidal fits. Throughout this Letter, error bars and quoted uncertainties denote pointwise 68\% bootstrap confidence intervals.}\label{fig:2}
\end{figure*}

Here we demonstrate coherent 3D transport and control of neutral-atom arrays using Trapwise Vector Feedback (TVF), a real-time hologram synthesis framework that independently programs each tweezer's amplitude and phase in time and space.
Validating this approach across both alkali and alkaline-earth platforms, we first quantify internal-state coherence during axial transport of $^{87}\mathrm{Rb}$ hyperfine qubits in non-magic-wavelength tweezers, where intensity-dependent differential light shifts are sensitive to phase-induced trap fluctuations.
We then apply the same phase-controlled 3D steering to $^{88}\text{Sr}$ arrays, combining independent trajectories with the narrow optical clock transition to demonstrate three axial primitives: parallel assembly of dense 3D lattices, collision-free interlayer block permutations, and layer-selective state protection.

\textit{Coherent transport along independent axial trajectories.}---Dynamic SLM holograms have been used to rearrange neutral-atom arrays~\cite{Lee_3D-rearrangement_2016_Ahn,Kim_dynamic-holography_2016_Ahn,Lin_AI-SLM_2025_Pan,Knottnerus_phase-interpolation_2025_Schreck}.
Here we report, to our knowledge, the first demonstration of coherent qubit transport with such holograms.
The experiment begins with a stochastically loaded array of $^{87}\mathrm{Rb}$ atoms trapped in $852~\mathrm{nm}$ optical tweezers with a trap depth of $U_0/k_{\mathrm B} \approx 0.4~\mathrm{mK}$.
The qubit is encoded in the hyperfine clock states $|F=1,m_F=0\rangle$ and $|F=2,m_F=0\rangle$. At this non-magic wavelength, variations in tweezer intensity shift the qubit transition frequency~\cite{Kuhr_dephasing_2005_Meschede,Yang_magic-intensity_2016_Zhan}, making the spin-echo contrast a sensitive probe of transport-induced dephasing.

To test whether qubits retain coherence along independently programmed axial trajectories, we randomly partition the array into three groups, simultaneously translating two in opposite axial directions while holding the third in the initial plane [Fig.~\ref{fig:2}(a)]. Each round trip comprises eight $1~\mu\mathrm{m}$ steps away from the initial plane and eight steps back to $z=0$, with a frame interval of $1.00~\mathrm{ms}$. Throughout transport, we apply a global $795~\mathrm{nm}$ Raman XY16 dynamical-decoupling sequence~\cite{Manetsch_6100-qubits_2025_Endres}.

We first probe qubit coherence by scanning the phase of the final Raman $\pi/2$ pulse [Fig.~\ref{fig:2}(b)].
After $192~\mu\mathrm{m}$ of axial transport, moving qubits retain $93.7\%$ of the static reference contrast at the same echo time.

To track the decay of the echo contrast, we sample four phases of the final Raman $\pi/2$ pulse at each echo time.
Exponential fits yield coherence times of $T_2=710~\mathrm{ms}$ for the two moving groups combined and $857~\mathrm{ms}$ for sites held during hologram updates, compared with $1034~\mathrm{ms}$ for a fixed hologram.
Interleaved measurements without push-out reveal no detectable excess atom loss at moving sites when averaged over all echo durations \cite{SM}.
Figure~\ref{fig:2}(c) summarizes the moving-to-static contrast ratios obtained from echo decay fits at various axial step sizes and round trips.

To test whether entanglement survives axial transport, we prepare five Bell pairs using Rydberg controlled-$Z$ gates [Fig.~\ref{fig:2}(d)]. After $16~\mu\mathrm{m}$ of axial transport, the even-parity population $P_{00}+P_{11}$ and parity oscillations pooled over all five pairs [Fig.~\ref{fig:2}(e,f)] yield a raw Bell-state fidelity $F$ of $89.07\%$. This is $99.4\%$ of the fidelity measured for an equal-duration static reference ($89.60\%$)~\cite{SM}.

\begin{figure}[!t]\centering
\includegraphics[width=\columnwidth]{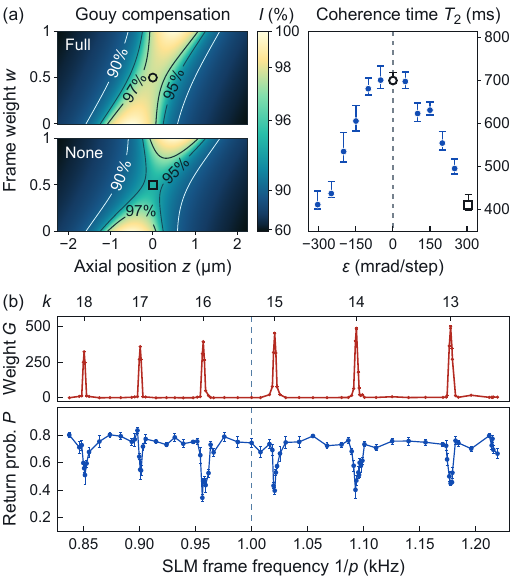}
\caption{Qubit coherence during hologram updates.
\textbf{(a)}~Left, calculated intensity during a $1~\mu\mathrm{m}$ upward step, normalized to the static peak. The origin lies midway between trap centers. The field weights are $1-w$ (outgoing) and $w$ (incoming). The open circle (full Gouy compensation) and square (no compensation) link the maps at $w=0.5$ to the $T_2$ scan (right).
\textbf{(b)}~Update spectral weight $G$ at the XY16 modulation frequency (top) and return probability $P$ (bottom). Top ticks label resonance orders $k$. The dashed line marks the frame rate in Fig.~2.}
\label{fig:3}
\end{figure}

\textit{Optical phase control and qubit coherence.}---
We now investigate how the optical phase of each tweezer affects qubit coherence during hologram updates. As the optical fields of successive holograms overlap and interfere, their relative phase determines the transient trap depth and hence the differential light shift experienced by the qubit.
For an axial displacement $\delta z$, constructive interference midway between successive trap centers requires a phase increment that accounts for both the propagation phase $2\pi\delta z/\lambda$ and the Gouy phase, as illustrated in Fig.~\ref{fig:3}(a).
For our $1~\mu\mathrm{m}$ steps, the Gouy phase compensation is $-305~\mathrm{mrad}$ on ascent and $+305~\mathrm{mrad}$ on descent.
We directly probe the sensitivity of qubit coherence to this phase by introducing an offset $\epsilon$ per upward step and reversing its sign on descent.
For moving qubits, the fitted coherence time $T_2$ increases from $410~\mathrm{ms}$ without Gouy compensation to $700~\mathrm{ms}$ with full compensation [Fig.~\ref{fig:3}(a)].

The opposite trajectories in Fig.~\ref{fig:2}(a) thus require different phase increments within the same hologram update, precluding a single global phase adjustment.
To meet these requirements simultaneously, we develop TVF, which independently corrects the complex coefficient of each trap using the residual between its calculated and target fields, with separate feedback gains for amplitude and phase~\cite{SM,DMS}.

We benchmark TVF by simulating the rearrangement of 1,024 traps into four layers.
At a common $1\%$ tolerance on the mean amplitude coefficient of variation, TVF reduces the standard deviation of the target-phase error by a factor of 64 relative to the best of three comparison methods~\cite{DiLeonardo_optimal-holograms_2007_Ruocco,Huang_phase-stable_2026_Liu,Hoare_I-SEH_2026_Tarbutt,Engel_dynamic-holograms_2026_Yao}.
When optimized separately for phase increments between successive frames, TVF achieves a 6.8-fold reduction in RMS error relative to WPGS.
We also clip SLM grey levels near the $2\pi$ phase wrap to suppress switching transients~\cite{SM}.

\begin{figure*}[!t]
\centering
\includegraphics[width=\textwidth]{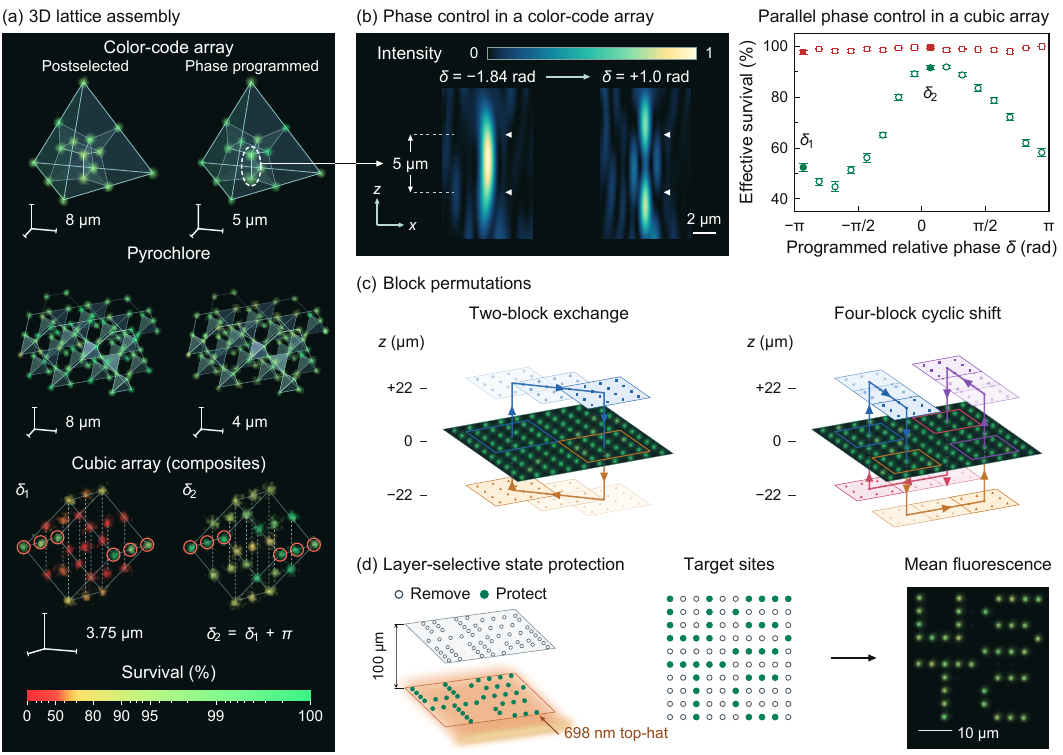}
\caption{Three-dimensional spatial operations in $^{88}\mathrm{Sr}$. Brightness indicates fluorescence. The shared color scale encodes survival (a), transfer success at $z=0$ (c), and retention at protected sites (d, right) on a logarithmic loss scale. In (a,b), effective survival is $\sqrt{P}$ for round-trip return probability $P$.
\textbf{(a)}~Layer-resolved fluorescence reconstructions (five planes for color-code and pyrochlore arrays, multiplane composites for the $3\times3\times3$ cubic array). Scale bars indicate minimum site spacing. Color-code arrays use phase postselection at $8~\mu\mathrm{m}$ and phase programming at $5~\mu\mathrm{m}$ without postselection. Pyrochlore arrays include all phases. In the cube, dashed lines link axial pairs. Red circles mark the six sites without axial neighbors.
\textbf{(b)}~Left, simulated intensities for the pair circled in white at inherited and programmed phases $\delta$, normalized to a common maximum. Triangles mark target planes. Right, effective survival versus $\delta$ for cubic sites with (green) and without (red) axial neighbors. Filled symbols mark $\delta_1$ and $\delta_2$ in (a).
\textbf{(c)}~Parallel block permutations in a $10\times10$ array ($4~\mu\mathrm{m}$ pitch). Colored arrows trace individual blocks through auxiliary planes. Transfer success measures detection at the destination conditional on initial source occupancy.
\textbf{(d)}~Layer-selective state protection. A transverse $698~\mathrm{nm}$ clock beam protects atoms at $z=0$ (filled circles) before atoms lifted by $100~\mu\mathrm{m}$ (open circles) are removed. Center, target pattern. Right, mean final fluorescence.}
\label{fig:4}
\end{figure*}

Even after these corrections, residual light shifts can drive coherent phase accumulation over many round trips when a harmonic of the round-trip frequency matches the XY16 modulation frequency $1/T_0=956.8~\mathrm{Hz}$. For a 16-frame round trip with frame interval $p$, this occurs at $16p=kT_0$. We scan $p$ and calculate the spectral weight $G$ of the updates at $1/T_0$ from the recorded frame times~\cite{SM}.
Six peaks in $G$ ($k=13,\ldots,18$) coincide with dips in return probability [Fig.~\ref{fig:3}(b)].
For the transport experiments in Fig.~\ref{fig:2}, we therefore choose $p=1.00~\mathrm{ms}$, between the $k=15$ and $k=16$ resonances, to suppress resonant phase accumulation.

\textit{Three-dimensional architecture operations.}---
We next use TVF to control the three-dimensional geometry of atom arrays.
Previous approaches to 3D assembly include sequential placement with a single moving tweezer~\cite{Barredo_3D-assembly_2018_Browaeys} and parallel sorting within preloaded layers~\cite{Lin_AI-SLM_2025_Pan}.
For the lattices in the top two rows of Fig.~\ref{fig:4}(a), we stochastically load $^{88}\mathrm{Sr}$ atoms into a $16\times16$ array of $813~\mathrm{nm}$ tweezers~\cite{Norcia_Sr-detection_2018_Kaufman,Cooper_alkaline-earth_2018_Endres} and transport selected atoms in parallel along independently programmed 3D trajectories.
This allows us to assemble lattices whose layers overlap substantially in lateral projection.
 In the middle row of Fig.~\ref{fig:4}(a), 80 target sites in five layers form a pyrochlore lattice of corner-sharing tetrahedra, a geometry proposed for Rydberg simulations of quantum spin ice~\cite{Shah_spin-ice_2025_Galitski}.
We also assemble tetrahedral lattices inspired by 3D color codes~\cite{Bombin_color-code_2007_Martin-Delgado}.

We reconstruct the lattices from layer-resolved fluorescence images.
In separate runs, we reverse the trajectories and measure the round-trip return probability $P$.
We quote $\sqrt{P}$ as an effective survival per leg, including losses during the hold and readout stages.
The effective survival reaches $99.23^{+0.16}_{-0.17}\%$ and $97.62^{+0.47}_{-0.48}\%$ for the $8$ and $4~\mu\mathrm{m}$ pyrochlore lattices, respectively, and $96.16^{+0.17}_{-0.17}\%$ for the $5~\mu\mathrm{m}$ color-code lattice~\cite{SM}.

As three-dimensional arrays become denser, optical phase emerges as an additional degree of freedom for engineering the trapping potential.
Whereas coherent transport requires controlling the phase difference between successive holograms, closely spaced tweezers interfere within a single hologram, making the trapping potential sensitive to their relative phase even at fixed positions.
In the denser color-code lattice, the closest axial pairs are separated by $5~\mu\mathrm{m}$, a distance we can transport atoms in a single axial step. These pairs are thus particularly sensitive to the relative phase and account for $82.5^{+1.6}_{-1.7}\%$ of all observed losses.
To reduce these losses, we program a fixed relative phase for the closest axial pair in the color-code array [Fig.~\ref{fig:4}(b), left].
In a separate 15-site unit, this raises the effective survival at the two sites from $72.1^{+2.7}_{-2.8}\%$ with the inherited phase to $99.0^{+0.5}_{-0.5}\%$, comparable to that of the remaining sites. Across the 15 sites, effective survival reaches $99.31^{+0.13}_{-0.14}\%$ [Fig.~\ref{fig:4}(a), top right].

To test whether optical phase control can suppress losses across multiple axial pairs simultaneously, we assemble a $3\times3\times3$ cubic array with a lattice spacing of $3.75~\mu\mathrm{m}$ and program a common relative phase for all 12 axial pairs.
Changing this phase from $\delta_1$ to $\delta_2=\delta_1+\pi$ increases the effective survival at the 21 sites with axial neighbors from $52.4^{+1.6}_{-1.7}\%$ to $91.6^{+0.8}_{-0.7}\%$ (Fig.~\ref{fig:4}(a,b)).

Beyond static geometries, temporary axial excursions also transform routing, allowing atoms to bypass occupied sites without in-plane detours even when the initial and final registers remain planar. We demonstrate this capability through parallel block permutations in a dense $10\times 10$ array with a $4~\mu\text{m}$ pitch [Fig.~\ref{fig:4}(c)].
We move selected blocks to auxiliary planes at $z = \pm 22~\mu\text{m}$, translate them laterally along direct paths, and return them to the working plane at $z = 0$.
With cooling off during transport, we exchange two $4\times4$ blocks diagonally or cycle four $3\times3$ blocks counterclockwise. For both operations, per-atom transfer success and spectator survival exceed $99.8\%$. In a separate test with 689-nm cooling, $98.3\%$ of the atoms survive 51 axial round trips ($9.18~\mathrm{mm}$ in total)~\cite{SM}.

Finally, we use axial separation to protect a selected layer of atoms with a single clock beam.
In a $10\times10$ array, we keep the 40 tweezers (patterned in ``USTC'') at $z=0$ and lift the other 60 tweezers out of the focal plane by $100~\mu\mathrm{m}$, as illustrated in Fig.~\ref{fig:4}(d).
A top-hat $698~\text{nm}$ clock beam with a waist of $\sim 30~\mu\text{m}$ along $z$ transfers the atoms in the focal plane from the ground state to the metastable ${}^{3}P_{0}$ state.
A resonant $461~\mathrm{nm}$ pulse then removes atoms remaining in the ground state.
After repumping, we return the lifted tweezers to $z = 0$ and image the array.
The net clearing probability, measured as the fraction of initially occupied lifted sites that are empty at readout, is $99.893^{+0.037}_{-0.038}\%$ at $100~\mu\mathrm{m}$.
Meanwhile, the protected sites retain $96.13^{+0.32}_{-0.33}\%$ of their initially detected atoms, close to $96.56^{+0.31}_{-0.32}\%$ measured for the same pulse sequence without lifting any tweezers.

\textit{Discussion and outlook.}---
Our results highlight two complementary roles of optical phase control in time and space. In Rb, the phase increment between successive frames controls the transient light shift during transport. In Sr, the relative phase between neighboring traps within a single frame affects the effective survival during assembly.

For quantum simulation, independent axial transport offers a way to dynamically tune interlayer interactions while preserving the geometry within each layer. For example, one could first prepare correlated many-body states independently in well-separated planes. After mapping the spins onto long-lived internal states for transport~\cite{Bluvstein_coherent-transport_2022_Lukin}, two selected planes could be brought into interaction range. The layer spacing would then tune the interactions.

For quantum computation, stacking functional zones along the optical axis could reduce the lateral footprint of a processor. Combined with layer-selective gates~\cite{Kusano_plane-selective_2025_Takahashi} and readout~\cite{Lis_omg_2023_Kaufman,Norcia_Yb-midcircuit_2023_Bloom,Singh_spectator-qubits_2023_Bernien}, this geometry could allow qubits to be measured in one plane while others are stored in a neighboring plane within the same field of view. A hybrid architecture could further combine the flexibility of SLMs for independent 3D routing with the speed of crossed AODs for in-plane transport~\cite{Bluvstein_coherent-transport_2022_Lukin} and emerging 3D acousto-optic deflectors for rapid collective axial steering~\cite{Picard_3D-AOD_2026_Endres,Lu_astigmatism-free_2026_Stamper-Kurn,Guo_acousto-optic-lens_2025_Kokkelmans}.

The refresh rate of our liquid-crystal SLMs limits the speed of axial transport. Recent experiments with a piston micromirror array demonstrated hologram updates at $1~\mathrm{kHz}$, with electronic programming accounting for most of the update time~\cite{Ammenwerth_UV-SLM_2025_Zeiher}. With faster drive electronics and a larger mirror stroke, such arrays could exceed our current refresh rate and shorten interlayer transfers.

\textit{Note.---} During the preparation of this manuscript, we became aware of two preprints reporting distinct approaches to three-dimensional rearrangement of neutral-atom arrays~\cite{Engel_dynamic-holograms_2026_Yao,Hoare_I-SEH_2026_Tarbutt}. Neither study reports a direct measurement of qubit coherence during axial transport. Here we perform such a measurement and further demonstrate 3D control primitives, including interlayer block permutations and layer-selective state protection.

\makeatletter
\let\auto@bib@innerbib\@empty
\makeatother
\linespread{.905}\selectfont
\definecolor{paperlink}{rgb}{0.78,0.00,0.39}
\newcommand{\paperlink}[2]{\href{#1}{\textcolor{paperlink}{#2}}}

\linespread{1}\selectfont

\end{document}